\documentclass[aps,pre,10pt,twocolumn,superscriptaddress,longbibliography, floatfix]{revtex4-2}
\usepackage{amsmath,amssymb,bm,graphicx,booktabs}
\usepackage{tikz}
\usepackage{placeins}

\usetikzlibrary{arrows.meta}
\usepackage[colorlinks=true,linkcolor=blue,citecolor=blue,urlcolor=blue]{hyperref}

\usepackage{xcolor}
\usepackage{braket}
\usepackage[caption=false]{subfig}

\begin{document}

\title{Triangular-lattice Toom's rule and the phase transition where it loses bistability}

\author{Chinmay Panchariya}
\affiliation{Department of Physics, Indian Institute of Science, 
Bengaluru 560012, India}

\author{David A. Huse}
\affiliation{Department of Physics, Princeton University, 
Princeton, New Jersey 08544, USA}

\begin{abstract}
We present and study a nonequilibrium ferromagnetic Ising model on the triangular lattice that is an analog of noisy Toom's rule dynamics.  At low temperatures and applied fields, the ordered phase is fully bistable: the nonequilibrium dynamics removes finite domains of the other phase.  We study the first-order phase transition that occurs as the field is increased, where one of the two ordered phases becomes unstable.  Large domains of the phase favored by the applied field have Kardar-Parisi-Zhang (KPZ) dynamics at this phase transition.  At this transition, the probability $P$ that an initially small domain spontaneously grows to large linear size $L$ scales as $\log{P}\sim -L^{1/2}$.  Such a domain of large linear size $L$ fluctuates around its triangular shape with a shape relaxation time $\sim L^{3/2}$, while it also typically shrinks away and vanishes on a longer time scale $\sim L^2$.  We expect the same scalings at this transition also in noisy Toom's rule dynamics.
\end{abstract}

\maketitle

\section{Non-Equilibrium Ising Model on a Triangular Lattice: Generalizing Toom's Rule}
\label{Sec:One}
Inspired by Toom's rule and its recent generalizations to squeezing codes~\cite{Toom1980, PhysRevLett.55.657, Barkema_2014, Kazemi2021genuine, PhysRevE.109.044141,  Lake2026, Dunnweber2026, stahl2026}, we consider more general non-equilibrium ferromagnetic Ising models.  Toom's rule on a square lattice introduces a directional bias (North-East) that stabilizes memory by eroding ``error'' domains.  The nonequilibrium (or equilibrium) dynamics of a long straight domain wall in the ordered phase of an Ising model can be described by the average normal velocity of the domain wall $v(\theta)$ as a function of the orientation angle $\theta$ of the domain wall.  In the ordered phase of the {\it equilibrium} Ising model in the absence of a symmetry-breaking field and with nonconserving stochastic dynamics (e.g., Glauber), straight domain walls on average do not move, so $v(\theta)=0$; curved domain walls move at a rate proportional to their local curvature.  Toom's rule is a nonequilibrium dynamics that instead has a nonzero $v(\theta)$ in the bistable phase, with $v(\theta)$ changing sign as a function of $\theta$, so that the nonequilibrium dynamics erodes away large finite domains of either phase within a background of the other phase, thus stabilizing both phases, even in the presence of a small enough nonzero symmetry-breaking field~\cite{inprep}. 

Let's first consider general $v(\theta)$, which can be expressed as its Fourier series:
\begin{equation}
v(\theta)=\sum_{\ell=0}^\infty v_\ell\cos{(\ell(\theta-\theta_\ell))}~.
\end{equation}
The convention we choose to define $\theta$ is the orientation angle of a vector normal to the domain wall that points into the down-magnetized phase, so $\theta$ is defined {\it modulo} $2\pi$.  Then $v(\theta)>0$ means the domain wall moves at that speed along this normal vector, so the up-magnetized domain is growing, while $v(\theta)<0$ means the down-magnetized domain is growing.  

If our nonequilibrium model has global $Z_2$ symmetry under flipping all Ising spins, then the velocity of motion of the domain wall with respect to the underlying lattice does not change under this global spin flip, which, with the above conventions, results in $v(\theta)=-v(\theta+\pi)$, so $v_\ell=0$ for all even values of $\ell$.   The $\ell=1$ contribution to $v(\theta)$ simply spatially translates large domains without eroding them.  Thus in this $Z_2$-symmetric case, it is the $\ell=3$ contribution that is the leading term that ballistically erodes the domains and thus makes the bistability robust to adding a small symmetry-breaking field (which contributes an $\ell=0$ term).  One consequence of this for Toom's rule is that as the domains move and erode away, they also become of a triangular shape, see, e.g., Fig S2 in Ref \cite{Kazemi2021genuine}. 

In this paper, we explore a triangular lattice Ising model whose stochastic nonequilibrium dynamics are invariant under spatial rotations of the system by angle $2\pi/3$.  Thus this model has $v_\ell=0$ except for values of $\ell$ that are integer multiples of 3.  This removes the ``distraction'' of the $\ell=1$ drive that is there in the usual Toom's rule, and lets us focus on the competition between the $\ell=3$ drive that stabilizes the bistable ordered phase for both signs of the magnetization and the $\ell=0$ applied field that favors one sign of the magnetization and when dominant removes the bistability of the ordered phase.  We particularly focus on the phase transition in a field at low or zero temperature where the bistability of the ordered phase is lost due to the applied field destabilizing one of the two ordered phases.

\subsection{Model definition}

\begin{figure}[!h]
    \centering
    \includegraphics[width=1.0\linewidth]{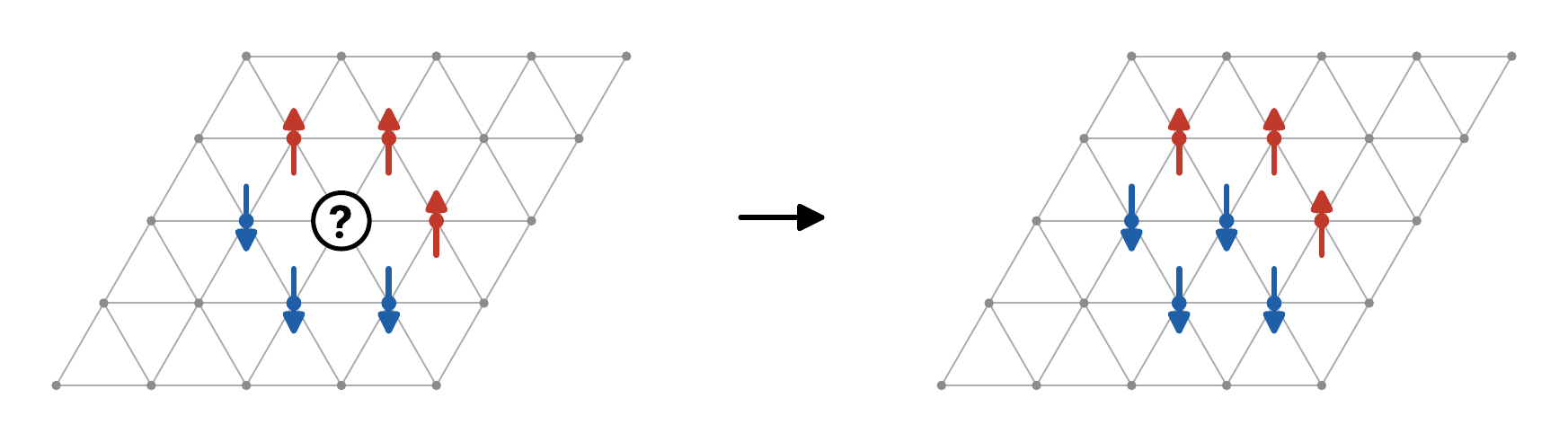}
    \caption{The nonequilibrium $\ell=3$ drive on the triangular lattice. Left: the site marked with a {\bf ?} is to be updated.  Its six nearest neighbors are in a ``bunched'' configuration, with three adjacent spins up and the other three down; the central spin may initially be in either state.  The drive acts only on this configuration and spatial rotations of it. Right: the state to which the central spin is updated deterministically by the drive, independent of $h$ and $T$. For this configuration and those obtained by a spatial rotation by $\pm 2\pi/3$ the spin is updated to be down, for the other three configurations of this type, it is updated to be up.}
    \label{fig:MaxDipole}
\end{figure}

Our model is a ferromagnetic Ising model on a triangular lattice with a uniform applied field $h$, temperature $T$, nearest-neighbor interactions $J=1$, and a nonequilibrium $\ell=3$ drive.  If the system has $N$ sites, one site is selected at random to be updated every increment $1/N$ of time.  If the local configuration of the 6 neighboring spins is as illustrated in Fig. \ref{fig:MaxDipole}, or any global spin flip or spatial $2\pi/3$ rotation of this pattern, then the state of the spin is updated deterministically to that dictated by the nonequilibrium drive, as shown.  For all of the $58=2^6 - 6$ other local configurations of the 6 neighboring spins, an equilibrium ``heat-bath'' update is done: the state of the updated spin is drawn from the equilibrium Boltzmann distribution; the drive does not act in these updates.
 
When the applied field and temperature are low enough, we are in the bistable phase, where large domains of one magnetization in the phase of the opposite-signed magnetization are eroded away by the nonequilibrium $\ell=3$ drive, so long-range-ordered phases with both signs of the magnetization are dynamically stable.  As the field is then increased, the field competes with the drive for finite domains of one sign, and the phase boundary of the bistable phase is reached when the field becomes large enough to dominate over the drive, removing the sign changes in $v(\theta)$ and thus destabilizing the phase with the magnetization opposite to that favored by the applied field.  It is this field-induced phase transition that we focus on in this paper. 
 
\subsection{Limit $T \rightarrow 0$}

The phase transition that we are studying occurs at a critical field $h_c(T)$ for $T$ less than a critical temperature $T_c$. We study this phase transition in the limit $T \rightarrow 0$, where it occurs at $h_c(T=0)=2$.  We take the limit with $(2-h)/T$ held fixed; it is this parameter that is varied to take us through the phase transition.  In this limit, we study the dynamics of a large finite domain of up spins, with all other spins down in an infinite system.  The other geometry we study is a single  domain wall with periodic boundary conditions along the direction parallel to the domain wall, with the system infinite in the direction normal to the domain wall.  In the $T\rightarrow 0$ limit, spin dynamics only occurs adjacent to the domain boundary, which is why we can simulate nominally infinite systems.  This model is such that these domain walls fluctuate strongly even in this zero-temperature limit.

Let the number of spins that are immediately adjacent to the domain boundary be $N$.  Then one of these spins is selected at random to be updated and the time is advanced by $1/N$.  This random selection of which spin to update next is one source of the stochasticity of the domain wall dynamics.  For most configurations of the 6 neighboring spins, the update is deterministic in this $T\rightarrow 0$ limit: if the drive term acts it determines the state of the updated spin.  For configurations for which the drive term does not act, the only cases where the update is stochastic are when the sum $\Sigma$ of the 6 neighboring spins is $\Sigma=-2$ and thus is almost exactly compensated by the applied field. This is the one case where the updated spin is chosen randomly, it is updated to down with probability $p$ and to up with probability ($1-p$), with   
\begin{equation}
    p = \frac{1}{1+\exp[-2(2-h)/T]}~.
    \label{eq:pashT}
\end{equation}
The phase boundary is at a critical value $p_c \cong 0.74333$, with bistability for $p$ such that $p_c\leq p\leq 1$.

\section{Phase Diagram}
\label{sec:Two}

\begin{figure}[t]
    \centering    \includegraphics[width=1.0\linewidth]{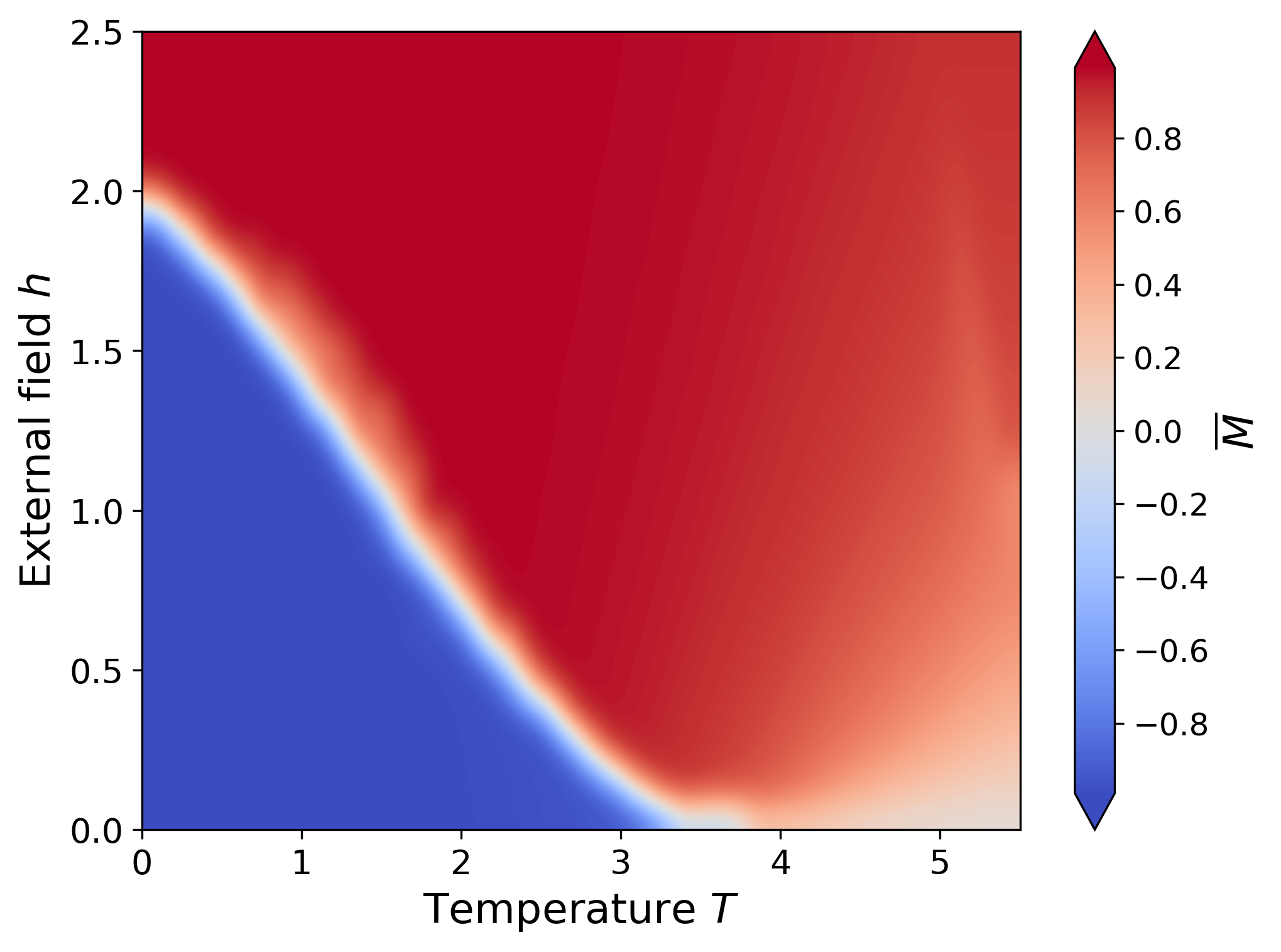}
    \caption{
    Rough phase diagram of the triangular-lattice model, obtained
    from simulations initialized with a triangular droplet of $+1$ spins embedded in a background of $-1$ spins. The color map shows the averages of the magnetization at time $t=10^5$. The white boundary marks the zero-velocity condition for the triangular interface, separating the phases where the droplet grows (red, no bistability) and shrinks (blue, bistable phase).
    }
    \label{fig:Phase Diagram}
\end{figure}

\begin{figure}[h!]
    \centering
    \includegraphics[width=1.0\linewidth]{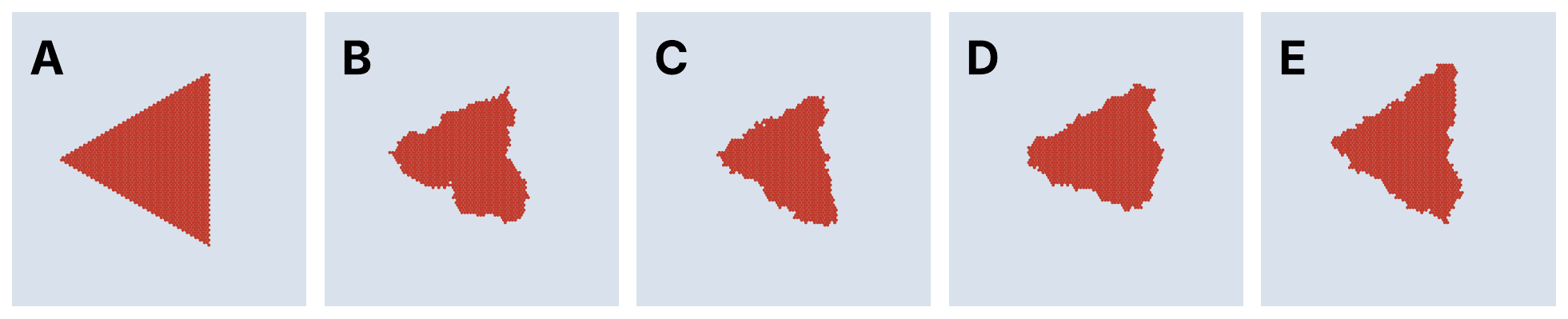}
    \caption{Time evolution at $T\to0$ of a triangular domain of $+1$
    spins (red) of side $L=60$ in a background of $-1$ spins (grey), at
    $p = 0.7264 \simeq p_c(L)$, the threshold for this droplet size.
    (A) Initial state, with edges oriented as described in the text;
    (B)--(E) configurations at time $t = 50, 200, 600, 1500$ in one trial of this dynamics. The domain
    neither grows nor shrinks appreciably, while its boundary fluctuates
    strongly.}
    \label{fig:ToomFrame}
\end{figure}

First, we obtain a rough phase diagram from stochastic simulations
of this model at $T>0$.  For each pair of temperature
$T$ and external field $h$, the system is initialized with a
triangular droplet of $+1$ spins embedded in a background of
$-1$ spins. The orientation of the triangle is chosen
consistently with the threefold anisotropy of the domain-wall
dynamics, so that it is approximately stable near the phase boundary, because those three orientations of the domain wall are those where the applied field and the nonequilibrium drive almost cancel, so $v(\theta)$ is near zero.  At the corners of these nearly-triangular domains, both the applied field and the nonequilibrium drive are working to grow the domain, but this is balanced by the strong curvature of the domain boundary; this curvature favors shrinking the domain. The rough phase diagram in Fig.~\ref{fig:Phase Diagram} is obtained from simulations on a $100\times100$ triangular lattice with periodic boundary conditions. Each run starts from a triangular droplet of $+1$ spins of perimeter $100$ lattice spacings in a background of $-1$ spins, oriented
as described above. Typical low-$T$ dynamics of such a
triangular domain near the phase boundary is shown in
Fig.~\ref{fig:ToomFrame} for a somewhat larger initial domain.

For each parameter pair $(T,h)$ we perform $N_r = 10$ independent runs.
From this initial condition, each is evolved up to a final time
$t_f = 10^5$, with time measured as defined in Sec.~\ref{Sec:One}. Near the
phase boundary, the system need not reach a steady state within this time,
so we do not average over time. Instead, we characterize each run by its
state at $t_f$. We consider the magnetization per site,
\begin{equation}
    M = \frac{1}{N_s}\sum_{i=1}^{N_s} s_i(t_f),
\end{equation}
where $N_s$ is the total number of sites. 

Repeating this over the desired range of $T$ and $h$ yields the rough phase diagram in
Fig.~\ref{fig:Phase Diagram}.  The color map displays
the averages of the magnetization. The phase boundary (white)
separates the bistable phase (blue), in which the
nonequilibrium $\ell=3$ drive shrinks the initial droplet and thus stabilizes both magnetized phases, from the field-dominated regime (red), where the applied magnetic field overcomes the nonequilibrium drive and destabilizes the phase with magnetization opposite to that favored by the field, so the droplet grows.  For the initially prepared triangular droplet, this phase boundary corresponds to the condition at which the average normal velocity of the domain wall vanishes.
Consequently, at the phase boundary the droplet roughly maintains its size and exhibits no systematic growth or shrinkage.  As we discuss below, this balance point between domain growth and shrinkage depends on the domain size, so this rough phase diagram has a small finite-size effect that overestimates the region occupied by the bistable phase.

This model also exhibits a critical point at $h=0$, which is not well-estimated or even well-displayed in the rough phase diagram that we show.  In a field-theoretic description of the dynamics at this critical point, the nonequilibrium drive term is third-order in the spatial derivative of the magnetization and thus irrelevant at this critical point, which remains in the same universality class as the equilibrium Ising critical point.  We do not investigate this $h=0$ critical point in this paper.

The vertical axis of the phase diagram corresponds
to the zero-temperature limit, $T=0$. Along this axis, for $h>0$
the dynamics can be parametrized by $p\in[0,1]$, the
probability of updating a spin to $-1$ in the marginal
$\Sigma=-2$ configuration, as introduced in the previous
section. From the heat-bath 
dynamics, this probability is given by (\ref{eq:pashT}).
A nontrivial value of $p$ in the limit $T\rightarrow 0$
is obtained by simultaneously taking $h\rightarrow 2$
while keeping $(2-h)/T$ fixed. The two limiting
endpoints at $T=0$ correspond to $p=1$ for
$h<2$ and $p=0$ for $h>2$.
Thus, $p$ provides a continuous parametrization of
the stochastic update rule in this joint zero-temperature, $h\rightarrow 2$ limit. The slope of the phase boundary at the $T=0$ axis defines the critical probability $p_c$, which marks the loss of bistability in the zero-temperature limit.

For most of the remainder of this paper, we will work only in this zero-temperature limit parameterized by $p$.
\section{Estimating $p_c$}
\label{sec:Three}

One way to get a more accurate estimate of the value of $p_c$ at this phase transition is to study a long domain wall that has its average orientation $\theta$ at the angle that minimizes $v(\theta)$.  Let's call this angle $\theta=0$.  This can be done by having periodic boundary conditions along the direction parallel to the domain wall that impose this average orientation.  In this zero-temperature limit there are no fluctuations of spins that are not adjacent to the domain wall, so the system may be taken to be infinite along the direction perpendicular to the domain wall; only the domain wall needs to be considered.  For $p<p_c$ the up-magnetized domain grows, $v(\theta)$ remains positive for all $\theta$, so the down-magnetized phase is not stable to the introduction of a large up-magnetized domain.  The phase transition is located via the fact that the minimum in $v(\theta)$ becomes $v=0$ at $p=p_c$.  For $p>p_c$, the minimum $v$ becomes negative, so we have bistability.

\begin{figure}[t]
    \centering
    \subfloat[\label{fig:v_vs_p}]{\includegraphics[width=\columnwidth]{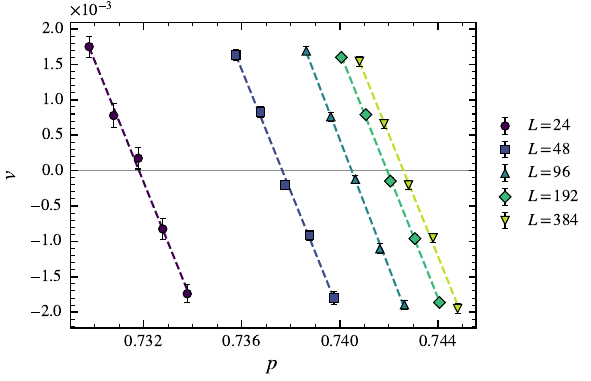}}\\[0.1cm]
    \subfloat[\label{fig:pc_vs_invL}]{\includegraphics[width=\columnwidth]{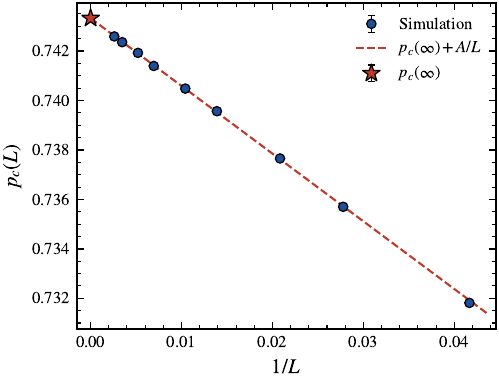}}
    \caption{Determination of $p_c$:
    (a) Domain-wall velocity $v$ versus $p$ for various $L$. %
    The dashed lines are
    linear fits, and their zero crossings give $p_c(L)$.
    (b) $p_c(L)$ versus $1/L$, with a fit to
    $p_c(\infty) - p_c(L) \sim 1/L$ extrapolating to $p_c(\infty) \cong 0.74333$ (star).}
    \label{fig:pc_scaling}
\end{figure}

To locate the transition, we consider a single domain wall of length $L$,
with periodic boundary conditions along the wall, and measure its mean
normal velocity $v$ once the wall has reached a steady state; see Fig.~\ref{fig:pc_scaling}. Because the
velocity depends on the orientation of the wall, we measure
$v$ for the orientation $\theta$ with the minimal velocity $v(\theta)$, where the $\ell=3$ drive is most opposed to the applied field $h$.  For fixed $L$, this $v$
depends approximately linearly on $p$ near the transition,
\begin{equation}
    v(p,L) \simeq \kappa(L)\left[p - p_c(L)\right],
\end{equation}
which defines the finite-size threshold $p_c(L)$ through
$v\big(p_c(L),L\big) = 0$. We have checked that $p_c(L)$ obtained in this
way does not change when the simulation time is increased further.

This driven domain wall has fluctuations in the universality class of the Kardar-Parisi-Zhang (KPZ) equation \cite{KPZ}, as shown in Ref. \cite{Barkema_2014} for standard Toom's rule dynamics.  The steady state transverse fluctuations of an infinite such domain wall are of magnitude $\sim \sqrt{\ell}$ for length scale $\ell$ parallel to the domain wall.  The periodic boundary conditions are suppressing these fluctuations at length scale $L$, thus reducing the r.m.s. fluctuations in the angle measured at this scale, $\langle\theta^2\rangle$, by an amount $\sim 1/L$.  At the transition $v(\theta)\sim \theta^2$, so this suppression of the angular fluctuations reduces the mean velocity by an amount $\sim 1/L$.

To obtain the thermodynamic-limit value
$p_c(\infty) = \lim_{L\to\infty} p_c(L)$, we use this finite-size
correction to the velocity of a KPZ interface,
\begin{equation}
    v(\infty) - v(L) \sim  L^{-1}~.
    \label{eq:vL_scaling}
\end{equation}
Since $v$ is linear in $p$ near the threshold, this implies
\begin{equation}
    p_c(\infty) - p_c(L) \sim \frac{1}{L}~.
    \label{eq:pcL}
\end{equation}
We have plotted $p_c(L)$ vs. $1/L$ for several $L$ values to get our estimate of $p_c = p_c (\infty)$:
\begin{equation}
    p_c \simeq 0.74333 \pm 0.00002~.
\end{equation}

\section{Domain Dynamics at the Transition}
\label{sec:Four}

Next we consider the dynamics of a large domain at this phase transition.  This domain is nearly stationary, with a triangular shape with 3 nearly straight edges joined at the corners of the triangle.  The curvature of the domain walls at the corners is of order one.  

Each of the edges of this triangular domain is undergoing KPZ fluctuations, with boundary conditions that couple it and connect it to the other two edges at the corners of this domain.  If the domain is of linear size $L$, these KPZ fluctuations, which are displacements of the domain walls by distances $\sim L^{1/2}$, occur on the KPZ time scale $\sim L^{3/2}$.  Thus these domains have one dynamic exponent $z_{shape}=3/2$ for these small fluctuations in the domain's shape, as we show below.  

During one ``epoch'' of these shape fluctuations, we find that the fluctuations to smaller size are more probable than those to larger size, so on average the domain size $L$ decreases by $\sim L^{1/2}$ during this time interval of duration $\sim L^{3/2}$.  This results in the domain shrinking with time as (on average): $dL/dt \sim -1/L$, which gives the domain a total lifetime that is $\sim L^2$, as we show below.  Thus there is a second dynamic exponent for the relaxation of the domain's size, $z_{size}=2$.

This discussion suggests a conjecture for the probability that an initially small domain will grow to a much larger linear size $L$.  To do that, it must do the less-likely thing of growing instead of shrinking during $\sim L^{1/2}$ epochs of the KPZ fluctuations.  So this suggests that the probability $P(L)$ that an initially small domain grows to linear size $L$ or larger decreases as: $\log{(P(L))} \sim -L^{1/2}$. Simulations of initially small domains support this (Appendix~\ref{app:growth}): over ten orders of magnitude in $P$, $\ln P$ stays close to linear in the square root of the domain's perimeter.

If we move past the transition to $p<p_c$, the critical domain linear size $L_c(p)$ for nucleation and growth scales as $L_c \sim 1/(p_c-p)$, so for $T>0$ the rate $R$ of local production of these nucleation events should scale with $p$ as $\log R \sim \log(P(L_c)) \sim -(p_c-p)^{-1/2}$.

\subsection{Relaxation of the shape of the domain}
\label{sec:shape_relax}

To test $z_{shape}=3/2$ directly, we suppress the slow shrinkage of the domain and hold its size fixed. Starting from a correctly oriented triangular domain of $A_0$ sites of $+1$ in a background of $-1$, we let the probability $p$ in the stochastic update [Eq.
~\eqref{eq:pashT}] depend on the instantaneous number $A(t)$ of $+1$ sites,
\begin{equation}
  p(A) =
  \begin{cases}
    p_0 + \Delta p, & A > A_0, \\
    p_0,            & A = A_0, \\
    p_0 - \Delta p, & A < A_0,
  \end{cases}
  \label{eq:area_feedback}
\end{equation}
where $p_0$ is set close to the finite-size threshold [Eq.~\eqref{eq:pcL}] for that size; it only centres the feedback window. Since $p$ is the probability of assigning $-1$ in the marginal configuration, a domain larger than $A_0$ tends to shrink and a smaller one to grow. We used two feedback strengths, $\Delta p = 0.03$ and $0.06$. For both, the area stays within a few sites of $A_0$, while the domain remains free to roughen and change shape, so the linear size $L \propto \sqrt{A_0}$ is fixed and only the shape fluctuates (Fig.~\ref{fig:area_control}). A related geometry, the anchored Toom interface, was shown to belong to the KPZ class in Ref.~\cite{Barkema_2014}. We studied nine sizes, $A_0 = 862$ to $31102$ ($L = 29$ to $176$), with $2000$ independent runs for each size and each value of $\Delta p$.  Each run lasts about $160$ shape relaxation times, of which the first $10\%$ is discarded.

\paragraph{Shape observables.}
We characterize the shape by complex moments of the boundary.  Parameterizing our lattice as being in the complex plane, and thus assigning the complex coordinate $w_j=x_j + iy_j$ to each boundary site $j$ (a site with at least one neighbouring spin of opposite sign), we define
\begin{equation}
  M_n(t) = \sum_{j \in \partial} \bigl( w_j(t) - \bar w(t) \bigr)^n ,
  \qquad
  \bar w = \frac{1}{N} \sum_{j \in \partial} w_j ,
  \label{eq:moments}
\end{equation}
where $N$ is the number of boundary sites. The average shape is invariant under a rotation by $2\pi/3$, $w - \bar w \to \omega (w - \bar w)$ with $\omega = e^{2\pi i/3}$, which maps $M_n \to \omega^n M_n$. Hence $\langle M_n \rangle = 0$ unless $n$ is a multiple of $3$. In particular $\langle M_2 \rangle = 0$, and $M_2$ measures fluctuations that distort the domain away from three-fold rotational symmetry, while $\langle M_3 \rangle \neq 0$ encodes the triangular shape and its orientation, and $\delta M_3 = M_3 - \langle M_3 \rangle$ measures fluctuations of the edges and corners.  We use the normalized autocorrelations
\begin{equation}
  C_n(t) =
  \frac{\mathrm{Re}\,\langle \delta M_n(t_0+t)\, \delta M_n^{*}(t_0) \rangle}
       {\langle |\delta M_n|^2 \rangle},
  \;
  \delta M_n = M_n - \langle M_n \rangle ,
  \label{eq:Cn}
\end{equation}
which are independent of $t_0$ in the steady state.

\paragraph{Scaling.}
For small fluctuations, $\delta M_n$ is linear in the normal displacements $\delta u_j$ of the boundary, $\delta M_n \simeq \sum_j K^{(n)}_j\, \delta u_j$, with weights $K^{(n)}_j$ that depend only on the position $s_j/L$ along the reference triangle (the induced shift of the centroid is included in $K^{(n)}_j$). If the boundary fluctuations obey dynamic scaling,
$\langle \delta u(s, t_0+t)\, \delta u(s', t_0) \rangle = L^{2\alpha}\, \mathcal{G}(s/L, s'/L; t/L^{z})$,
all powers of $L$ are common to the numerator and the denominator of Eq.~\eqref{eq:Cn} and cancel, so that
\begin{equation}
  C_n(t; L) = \mathcal{C}_n\!\left( t/L^{z} \right).
  \label{eq:Cn_collapse}
\end{equation}
Curves for different $L$ therefore collapse when plotted against $t/L^{z}$, and any characteristic decay time scales as $\tau_n \propto L^{z}$, with the same $z = z_{shape}$ for every $n$; only the scaling functions $\mathcal{C}_n$ differ.

\paragraph{Choice of $M_2$.}
Although $M_3$ is the natural measure of the triangular shape, $M_2$ is the better probe of $z_{shape}$, for three reasons. First, $\langle M_2 \rangle = 0$ exactly, so no mean has to be estimated. For $M_3$ the large mean must be subtracted, and subtracting the time average of each run biases the connected correlation by $\approx -2\tau_3/T$, with $T$ the duration of the run, which is comparable to $C_3$ itself in its tail; we therefore subtract the mean over all runs. Second, $C_2$ decays as a single exponential over two to three decades, whereas $C_3$ shows a faster initial decay followed by a slower tail, so it is not characterized by a single time. Third, $\tau_2$ is about $1.5$ times longer than the corresponding decay time of $C_3$, so $C_2$ probes longer times, where the universal behaviour is expected.

\begin{figure}[t]
    \centering
    \includegraphics[width=\columnwidth]{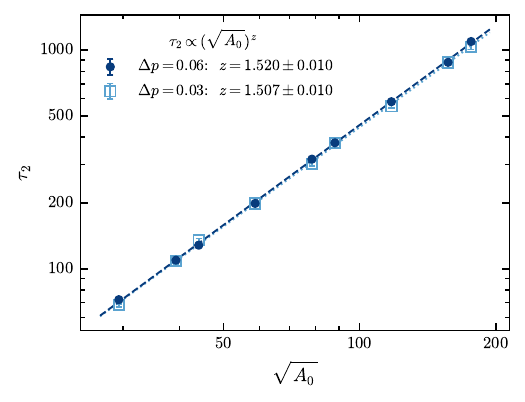}
    \caption{Shape relaxation of area-controlled domains. Decay time $\tau_2$ of the autocorrelation $C_2(t)$ of the second boundary moment, plotted against the linear size $L = \sqrt{A_0}$ on logarithmic axes, for $\Delta p = 0.06$ (filled circles) and $\Delta p = 0.03$ (open squares), with $2000$ runs per size. The lines are power-law fits, $\tau_2 \propto L^{z}$, with $z = 1.520 \pm 0.010$ for $\Delta p = 0.06$ and $z = 1.507 \pm 0.010$ for $\Delta p = 0.03$, both consistent with the KPZ value $z_{shape} = 3/2$.}
    \label{fig:tau_shape}
\end{figure}

\paragraph{Results.}
We obtain $\tau_2$ from a fit of $\ln C_2$ over $\tau_0 < t < 4\tau_0$, where $C_2(\tau_0) = 1/e$, with errors from a jackknife over $20$ batches of $100$ runs. Figure~\ref{fig:tau_shape} shows $\tau_2$ against $L = \sqrt{A_0}$ for $\Delta p = 0.06$ and $0.03$: a power-law fit gives $z = 1.520 \pm 0.010$ for $\Delta p = 0.06$ and $z = 1.507 \pm 0.010$ for $\Delta p = 0.03$, in agreement with the expected KPZ value $z_{shape} = 3/2$, with $\tau_2 \simeq 0.45\, L^{3/2}$. The collapse of $C_2(t)$ against $t/L^{3/2}$ for all sizes is shown in Fig.~\ref{fig:C2_collapse}, and $C_3(t)$ in Fig.~\ref{fig:C3_pinned}; further details of the area-controlled runs are collected in Appendix B. 

\subsection{Relaxation of the size of the domain}
\label{sec:size_relax}

Without area control, every finite domain at the transition eventually shrinks and disappears, so its relevant dynamics are its lifetime and the decay of its area. We start from the same correctly oriented triangle as in Sec.~\ref{sec:shape_relax}, now at the fixed value $p = 0.74334 \cong p_c$, without feedback, and follow each run until the domain disappears. We studied eight initial sizes, $A_0 = 862$ to $98347$ ($L = \sqrt{A_0} = 29$ to $314$), with $2000$ runs for each; every domain disappeared well before $t = 4A_0$, about ten mean lifetimes. We denote by $\langle A(t) \rangle$ the average of $A$ over runs at fixed $t$, with $A = 0$ after a domain has disappeared, and by $T$ the lifetime of a run.

The argument at the beginning of this section gives $dL/dt \sim -1/L$, that is, $d\langle A\rangle/dt \sim L\,dL/dt$ independent of $L$: after an initial transient, during which the straight edges of the initial triangle develop their KPZ roughness on the time scale $\tau_2 \propto L^{3/2}$, the mean area should decrease linearly in time at a size-independent rate, so that $\langle T \rangle \propto A_0 = L^2$ and $z_{size} = 2$. At times of order and beyond $\langle T \rangle$, the decay of $\langle A(t)\rangle$ ends in a tail due to long-lived domains.

\begin{figure}[h!]
    \centering
    \includegraphics[width=\columnwidth]{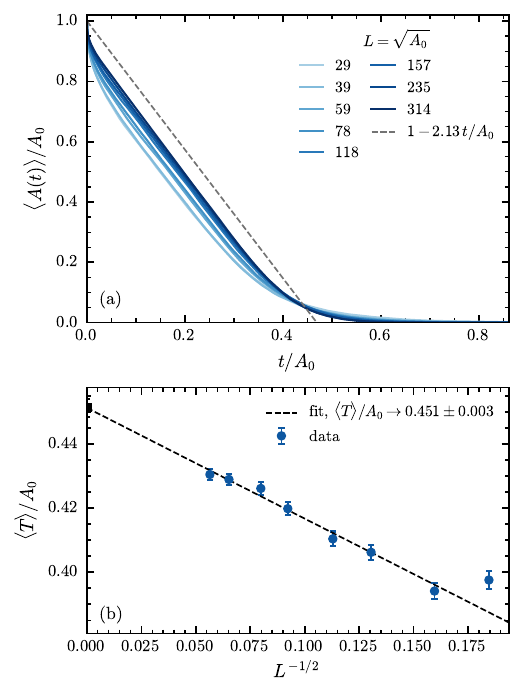}
    \caption{Size relaxation of free domains at $p = 0.74334\cong p_c$. (a) Mean area $\langle A(t)\rangle/A_0$, averaged over $2000$ runs at fixed $t$ with $A = 0$ after a domain has disappeared, against $t/A_0$ for eight sizes, $L = \sqrt{A_0} = 29$ to $314$. After an initial transient the area decreases linearly at a nearly size-independent rate; the dashed line is $1 - r\,t/A_0$ with the mean rate $r$. The tail comes from domains that live longer than the mean lifetime. (b) Mean lifetime $\langle T\rangle$ divided by $A_0$, against $L^{-1/2}$. The dashed line is a linear fit to the sizes with $L \geq 40$, which extrapolates to $\langle T\rangle/A_0 = 0.451 \pm 0.003$ for $L \to \infty$, so that $\langle T\rangle \propto L^2$.}
    \label{fig:size_relax}
\end{figure}

Figure~\ref{fig:size_relax}(a) shows these three regimes. Plotted against $t/A_0$, the curves for all sizes decrease with the same slope after the transient. We define the linear decay rate $r = -d\langle A \rangle/dt$ by a straight-line fit to $\langle A(t) \rangle$ between $t = 2\tau_2$ and the time at which $1\%$ of the domains have disappeared. It is nearly independent of size, $r \approx 2.1$, varying by about $2\%$ for $L = 29$ to $235$ and reaching $r = 2.17$ at $L = 314$ (Fig.~\ref{fig:decay_rate}).

The mean lifetime grows as $\langle T \rangle \propto L^{z}$ with $z = 2.038 \pm 0.002$ over all sizes; the local exponent between the two largest sizes is $2.012$. The small excess over $z = 2$ comes from the initial transient. For every size, $\langle T \rangle = (A_0 - \Delta A)/r$ to within $1\%$, where $\Delta A$ is the area lost during the transient in excess of the linear decay. We find $\Delta A \propto L^{1.6}$, close to the $L^{3/2}$ expected if the excess loss accumulates over the shape relaxation time $\tau_2 \propto L^{3/2}$ (Fig.~\ref{fig:transient_loss}), so $\Delta A/A_0$ falls from $18\%$ to $7\%$ over our range of sizes. Correspondingly, $\langle T \rangle / A_0$ approaches a constant with corrections $\propto L^{-1/2}$, and extrapolates to $\langle T \rangle / A_0 = 0.451 \pm 0.003 \approx 1/r$ [Fig.~\ref{fig:size_relax}(b)]. The size of the domain therefore relaxes with $z_{size} = 2$, distinct from the shape relaxation with $z_{shape} = 3/2$.

The distribution of lifetimes narrows relative to its mean as $L$ increases: $\sigma_T / \langle T \rangle$ decreases from $0.31$ to $0.17$ over our range, roughly as $L^{-1/4}$ (Fig.~\ref{fig:lifetime_dist}).  This is as expected: the bulk of the decay of the domain occurs in of order $L^{1/2}$ steps, each of which is a random change in $L$ by of order $L^{1/2}$ that occurs on the KPZ time scale $\sim L^{3/2}$.  Thus the relative standard deviation $\sigma_T / \langle T \rangle$ is expected to scale as $L^{-1/4}$, consistent with what is seen.

{\it Acknowledgements:}  We thank Ethan Lake, Nick O'Dea and Grace Sommers for discussions and for collaboration on upcoming related work.  Numerical work was completed using computational resources managed and supported by Princeton Research Computing, a consortium of groups including the Princeton Institute for Computational Science
and Engineering (PICSciE) and the Office of Information
Technology’s High Performance Computing Center and
Visualization Laboratory at Princeton University.

\FloatBarrier          

\appendix
\FloatBarrier

\section{Growth of small domains}
\label{app:growth}

\begin{figure}[tbp]
    \centering
    \includegraphics[width=\columnwidth]{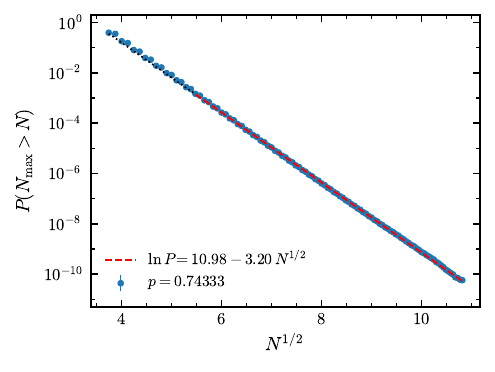}
    \caption{Probability $P(N_{\max} > N)$ that a domain started as a four-site diamond reaches more than $N$ sites adjacent to its domain wall before it disappears, at $p = 0.74333 \cong p_c$, from $5.5 \times 10^{11}$ runs, on a logarithmic scale against $N^{1/2}$. Statistical errors are smaller than the symbols except at the largest $N$. The dashed line is the fit $\ln P = 10.98 - 3.20\,N^{1/2}$ to $N \geq 30$, continued as a dotted line to smaller $N$.}
    \label{fig:diamond}
\end{figure}

To test the conjecture $\log P(L) \sim -L^{1/2}$, we start each run from the smallest domain that can grow. A single site cannot grow, a domain of two adjacent sites can only grow into a triangle, and the triangle only into a four-site diamond, so each run starts from the diamond, at $p = 0.74333 \cong p_c$, and continues until the domain disappears. We record the largest number $N_{\max}$ of sites adjacent to the domain wall that the domain reaches during its lifetime; $N$ measures the perimeter, so $N \propto L$, and $N = 14$ for the diamond itself. Figure~\ref{fig:diamond} shows the probability $P(N_{\max} > N)$ from $5.5 \times 10^{11}$ runs. Over the ten orders of magnitude that it spans, $\ln P$ stays close to the conjectured linear dependence on $N^{1/2}$; a fit for $N \geq 30$ gives $\ln P = 10.98 - 3.20\,N^{1/2}$. There is a very weak but statistically significant curvature not visible in Figure~\ref{fig:diamond}.

\FloatBarrier
\section{Area-controlled domains}
\label{app:shape}

\begin{figure}[tbp]
    \centering
    \includegraphics[width=\columnwidth]{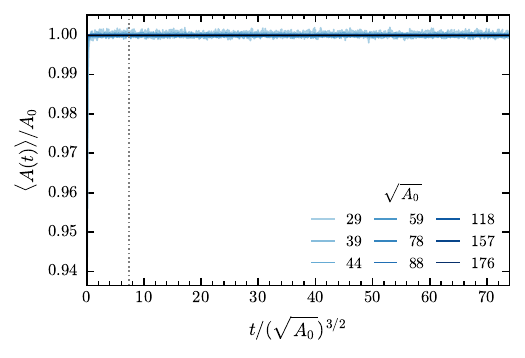}
    \caption{Area control. Mean area $\langle A(t)\rangle/A_0$ for all nine sizes with $\Delta p = 0.06$; $\Delta p = 0.03$ is similar. Time is scaled by $(\sqrt{A_0})^{3/2}$. The initial triangle first loses some area while its edges roughen; afterward, the area is held within a few sites of $A_0$.  The dotted line marks the end of the initial $10\%$ of each run, which is discarded.
    }
    \label{fig:area_control}
\end{figure}

\begin{figure}[tbp]
    \centering
    \includegraphics[width=\columnwidth]{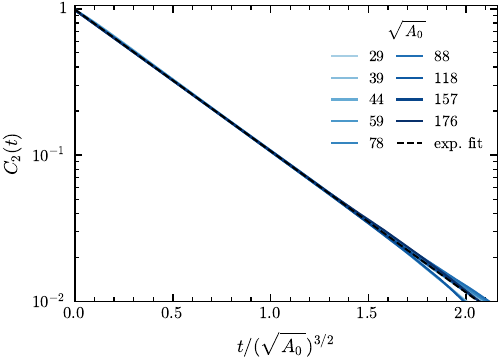}
    \caption{Autocorrelation $C_2(t)$ of the second boundary moment for all nine sizes, averaged over the two feedback windows, plotted against $t/L^{3/2}$ with $L = \sqrt{A_0}$. Each curve is cut where it falls below $0.01$ or below twice its jackknife error. The dashed line is a single exponential fitted to the pooled data ($0.05 < C_2 < 0.8$), corresponding to $\tau_2 \simeq 0.45\, L^{3/2}$.}
    \label{fig:C2_collapse}
\end{figure}

\begin{figure}[tbp]
    \centering
    \includegraphics[width=\columnwidth]{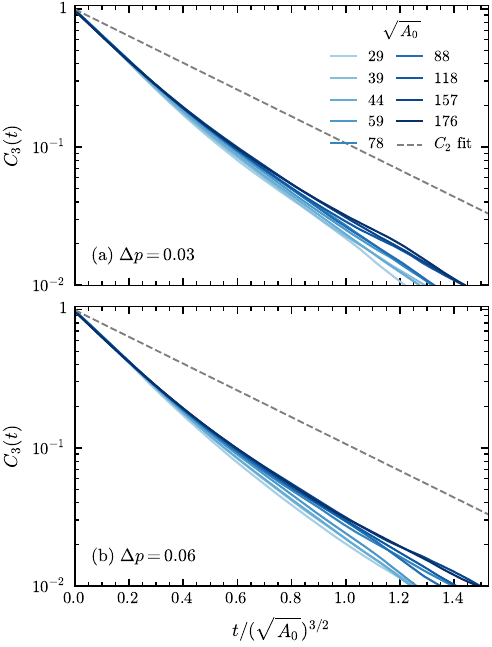}
    \caption{Autocorrelation $C_3(t)$ of the third boundary moment, with the ensemble mean $\langle M_3 \rangle$ subtracted, for (a) $\Delta p = 0.03$ and (b) $\Delta p = 0.06$, plotted against $t/L^{3/2}$ with $L = \sqrt{A_0}$. Curves are cut as in Fig.~\ref{fig:C2_collapse}. The grey dashed line is the $C_2$ fit of Fig.~\ref{fig:C2_collapse}.}
    \label{fig:C3_pinned}
\end{figure}

This appendix collects supporting results for the area-controlled runs of Sec.~\ref{sec:shape_relax}. All data are averages over $2000$ independent runs for each size and each value of $\Delta p$, with $L = \sqrt{A_0}$ ranging from $29$ to $176$. Figure~\ref{fig:area_control} shows that the feedback of Eq.~\eqref{eq:area_feedback} holds the area at its target.  %
Figures~\ref{fig:C2_collapse} and~\ref{fig:C3_pinned} show the autocorrelations of the second and third boundary moments.

\FloatBarrier
\section{Free domains}
\label{app:size}

\begin{figure}[tbp]
    \centering
    \includegraphics[width=\columnwidth]{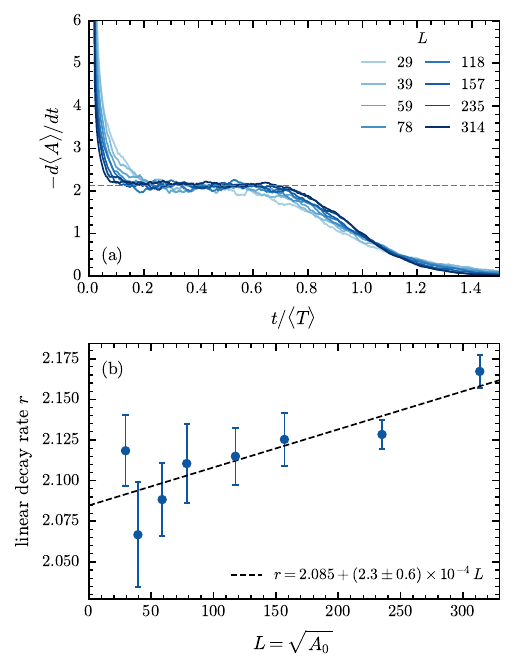}
    \caption{Decay of the mean area of free domains. (a) Local decay rate $-d\langle A\rangle/dt$, computed over a sliding window of $4\%$ of $\langle T\rangle$, against $t/\langle T\rangle$ for all eight sizes. After the initial transient it settles to a plateau, the linear regime, and then falls to zero as the domains disappear. The dashed line is the mean of the fitted linear decay rates. (b) Linear decay rate $r$, from a straight-line fit to $\langle A(t)\rangle$ between $t = 2\tau_2$ and the time at which $1\%$ of the domains have disappeared, against $L = \sqrt{A_0}$, with a linear fit. For the smallest size, where these two times nearly coincide, the fit starts at $0.3$ times the latter. Errors are jackknife estimates over $20$ batches of $100$ runs.}
    \label{fig:decay_rate}
\end{figure}

\begin{figure}[tbp]
    \centering
    \includegraphics[width=\columnwidth]{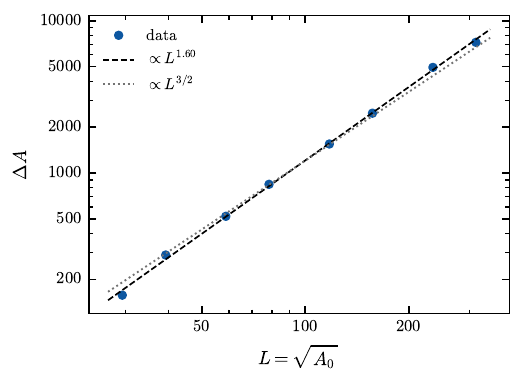}
    \caption{Area $\Delta A$ lost during the initial transient in excess of the linear decay, defined as $A_0$ minus the $t = 0$ intercept of the linear fit to $\langle A(t)\rangle$, against $L = \sqrt{A_0}$. The dashed line is a power-law fit; the dotted line shows $L^{3/2}$, the scaling expected if the excess loss accumulates over the shape relaxation time $\tau_2 \propto L^{3/2}$.}
    \label{fig:transient_loss}
\end{figure}

\begin{figure}[tbp]
    \centering
    \includegraphics[width=\columnwidth]{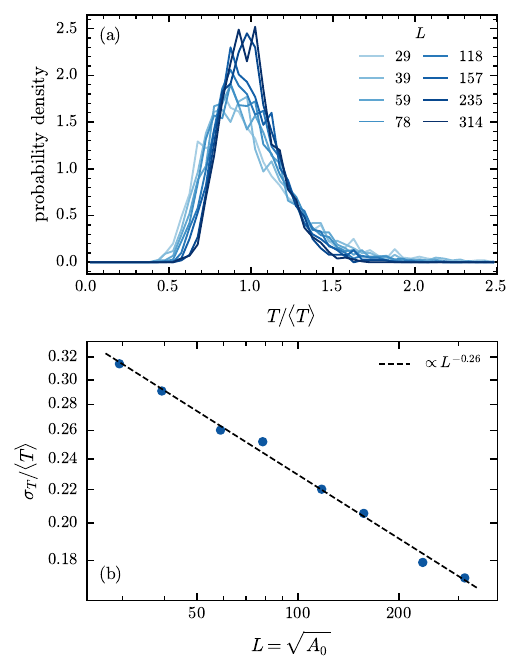}
    \caption{Lifetimes of free domains. (a) Distribution of the lifetime $T$, scaled by its mean $\langle T\rangle$, for all eight sizes. (b) Relative width $\sigma_T/\langle T\rangle$ of the distribution against $L = \sqrt{A_0}$, with a power-law fit.}
    \label{fig:lifetime_dist}
\end{figure}

This appendix collects supporting results for the free domains of Sec.~\ref{sec:size_relax}, at $p = 0.74334 \cong p_c$, with $2000$ runs for each of eight sizes, $L = \sqrt{A_0} = 29$ to $314$. Figure~\ref{fig:decay_rate} shows the linear regime of the area decay and the size independence of its rate, Fig.~\ref{fig:transient_loss} the area lost during the initial transient, and Fig.~\ref{fig:lifetime_dist} the distribution of lifetimes.

\FloatBarrier         
\bibliographystyle{apsrev4-2}
\bibliography{ref}

\begin{thebibliography}{10}%
\makeatletter
\providecommand \@ifxundefined [1]{%
 \@ifx{#1\undefined}
}%
\providecommand \@ifnum [1]{%
 \ifnum #1\expandafter \@firstoftwo
 \else \expandafter \@secondoftwo
 \fi
}%
\providecommand \@ifx [1]{%
 \ifx #1\expandafter \@firstoftwo
 \else \expandafter \@secondoftwo
 \fi
}%
\providecommand \natexlab [1]{#1}%
\providecommand \enquote  [1]{``#1''}%
\providecommand \bibnamefont  [1]{#1}%
\providecommand \bibfnamefont [1]{#1}%
\providecommand \citenamefont [1]{#1}%
\providecommand \href@noop [0]{\@secondoftwo}%
\providecommand \href [0]{\begingroup \@sanitize@url \@href}%
\providecommand \@href[1]{\@@startlink{#1}\@@href}%
\providecommand \@@href[1]{\endgroup#1\@@endlink}%
\providecommand \@sanitize@url [0]{\catcode `\\12\catcode `\$12\catcode
  `\&12\catcode `\#12\catcode `\^12\catcode `\_12\catcode `\%12\relax}%
\providecommand \@@startlink[1]{}%
\providecommand \@@endlink[0]{}%
\providecommand \url  [0]{\begingroup\@sanitize@url \@url }%
\providecommand \@url [1]{\endgroup\@href {#1}{\urlprefix }}%
\providecommand \urlprefix  [0]{URL }%
\providecommand \Eprint [0]{\href }%
\providecommand \doibase [0]{https://doi.org/}%
\providecommand \selectlanguage [0]{\@gobble}%
\providecommand \bibinfo  [0]{\@secondoftwo}%
\providecommand \bibfield  [0]{\@secondoftwo}%
\providecommand \translation [1]{[#1]}%
\providecommand \BibitemOpen [0]{}%
\providecommand \bibitemStop [0]{}%
\providecommand \bibitemNoStop [0]{.\EOS\space}%
\providecommand \EOS [0]{\spacefactor3000\relax}%
\providecommand \BibitemShut  [1]{\csname bibitem#1\endcsname}%
\let\auto@bib@innerbib\@empty
\bibitem [{\citenamefont {Toom}(1980)}]{Toom1980}%
  \BibitemOpen
  \bibfield  {author} {\bibinfo {author} {\bibfnamefont {A.~L.}\ \bibnamefont
  {Toom}},\ }in\ \href@noop {} {\emph {\bibinfo {booktitle} {Multicomponent
  Random Systems}}},\ \bibinfo {series} {Advances in Probability and Related
  Topics}, Vol.~\bibinfo {volume} {6},\ \bibinfo {editor} {edited by\ \bibinfo
  {editor} {\bibfnamefont {R.~L.}\ \bibnamefont {Dobrushin}}\ and\ \bibinfo
  {editor} {\bibfnamefont {Y.~G.}\ \bibnamefont {Sinai}}}\ (\bibinfo
  {publisher} {Marcel Dekker},\ \bibinfo {address} {New York},\ \bibinfo {year}
  {1980})\ pp.\ \bibinfo {pages} {549--575}\BibitemShut {NoStop}%
\bibitem [{\citenamefont {Bennett}\ and\ \citenamefont
  {Grinstein}(1985)}]{PhysRevLett.55.657}%
  \BibitemOpen
  \bibfield  {author} {\bibinfo {author} {\bibfnamefont {C.~H.}\ \bibnamefont
  {Bennett}}\ and\ \bibinfo {author} {\bibfnamefont {G.}~\bibnamefont
  {Grinstein}},\ }\href {https://doi.org/10.1103/PhysRevLett.55.657} {\bibfield
   {journal} {\bibinfo  {journal} {Phys. Rev. Lett.}\ }\textbf {\bibinfo
  {volume} {55}},\ \bibinfo {pages} {657} (\bibinfo {year} {1985})}\BibitemShut
  {NoStop}%
\bibitem [{\citenamefont {Barkema}\ \emph {et~al.}(2014)\citenamefont
  {Barkema}, \citenamefont {Ferrari}, \citenamefont {Lebowitz},\ and\
  \citenamefont {Spohn}}]{Barkema_2014}%
  \BibitemOpen
  \bibfield  {author} {\bibinfo {author} {\bibfnamefont {G.~T.}\ \bibnamefont
  {Barkema}}, \bibinfo {author} {\bibfnamefont {P.~L.}\ \bibnamefont
  {Ferrari}}, \bibinfo {author} {\bibfnamefont {J.~L.}\ \bibnamefont
  {Lebowitz}},\ and\ \bibinfo {author} {\bibfnamefont {H.}~\bibnamefont
  {Spohn}},\ }\href {https://doi.org/10.1103/PhysRevE.90.042116} {\bibfield
  {journal} {\bibinfo  {journal} {Phys. Rev. E}\ }\textbf {\bibinfo {volume}
  {90}},\ \bibinfo {pages} {042116} (\bibinfo {year} {2014})}\BibitemShut
  {NoStop}%
\bibitem [{\citenamefont {Kazemi}\ and\ \citenamefont
  {Weimer}(2021)}]{Kazemi2021genuine}%
  \BibitemOpen
  \bibfield  {author} {\bibinfo {author} {\bibfnamefont {J.}~\bibnamefont
  {Kazemi}}\ and\ \bibinfo {author} {\bibfnamefont {H.}~\bibnamefont
  {Weimer}},\ }\href@noop {} {\bibinfo {title} {Genuine bistability in open
  quantum many-body systems}} (\bibinfo {year} {2021}),\ \Eprint
  {https://arxiv.org/abs/2111.05352} {arXiv:2111.05352 [quant-ph]} \BibitemShut
  {NoStop}%
\bibitem [{\citenamefont {Ray}\ \emph {et~al.}(2024)\citenamefont {Ray},
  \citenamefont {Laflamme},\ and\ \citenamefont
  {Kubica}}]{PhysRevE.109.044141}%
  \BibitemOpen
  \bibfield  {author} {\bibinfo {author} {\bibfnamefont {A.}~\bibnamefont
  {Ray}}, \bibinfo {author} {\bibfnamefont {R.}~\bibnamefont {Laflamme}},\ and\
  \bibinfo {author} {\bibfnamefont {A.}~\bibnamefont {Kubica}},\ }\href
  {https://doi.org/10.1103/PhysRevE.109.044141} {\bibfield  {journal} {\bibinfo
   {journal} {Phys. Rev. E}\ }\textbf {\bibinfo {volume} {109}},\ \bibinfo
  {pages} {044141} (\bibinfo {year} {2024})}\BibitemShut {NoStop}%
\bibitem [{\citenamefont {Lake}\ and\ \citenamefont {Ro}(2026)}]{Lake2026}%
  \BibitemOpen
  \bibfield  {author} {\bibinfo {author} {\bibfnamefont {E.}~\bibnamefont
  {Lake}}\ and\ \bibinfo {author} {\bibfnamefont {S.}~\bibnamefont {Ro}},\
  }\href {https://arxiv.org/abs/2509.20730} {\bibinfo {title} {Squeezing codes:
  robust fluctuation-stabilized memories}} (\bibinfo {year} {2026}),\ \Eprint
  {https://arxiv.org/abs/2509.20730} {arXiv:2509.20730 [cond-mat.stat-mech]}
  \BibitemShut {NoStop}%
\bibitem [{\citenamefont {Dünnweber}\ \emph {et~al.}(2026)\citenamefont
  {Dünnweber}, \citenamefont {Styliaris},\ and\ \citenamefont
  {Trivedi}}]{Dunnweber2026}%
  \BibitemOpen
  \bibfield  {author} {\bibinfo {author} {\bibfnamefont {G.}~\bibnamefont
  {Dünnweber}}, \bibinfo {author} {\bibfnamefont {G.}~\bibnamefont
  {Styliaris}},\ and\ \bibinfo {author} {\bibfnamefont {R.}~\bibnamefont
  {Trivedi}},\ }\href {https://arxiv.org/abs/2601.20818} {\bibinfo {title}
  {Quantum memory and autonomous computation in two dimensions}} (\bibinfo
  {year} {2026}),\ \Eprint {https://arxiv.org/abs/2601.20818} {arXiv:2601.20818
  [quant-ph]} \BibitemShut {NoStop}%
\bibitem [{\citenamefont {Stahl}\ \emph {et~al.}(2026)\citenamefont {Stahl},
  \citenamefont {Lake},\ and\ \citenamefont {Khemani}}]{stahl2026}%
  \BibitemOpen
  \bibfield  {author} {\bibinfo {author} {\bibfnamefont {C.}~\bibnamefont
  {Stahl}}, \bibinfo {author} {\bibfnamefont {E.}~\bibnamefont {Lake}},\ and\
  \bibinfo {author} {\bibfnamefont {V.}~\bibnamefont {Khemani}},\ }\href
  {https://arxiv.org/abs/2607.01231} {\bibinfo {title} {Brownian ratchets and
  pumps universally simulate many-body active dynamics}} (\bibinfo {year}
  {2026}),\ \Eprint {https://arxiv.org/abs/2607.01231} {arXiv:2607.01231
  [cond-mat.stat-mech]} \BibitemShut {NoStop}%
\bibitem [{\citenamefont {Blanch}\ \emph {et~al.}()\citenamefont {Blanch} \emph
  {et~al.}}]{inprep}%
  \BibitemOpen
  \bibfield  {author} {\bibinfo {author} {\bibfnamefont {S.}~\bibnamefont
  {Blanch}} \emph {et~al.},\ }\bibinfo {note} {in preparation}\BibitemShut
  {NoStop}%
\bibitem [{\citenamefont {Kardar}\ \emph {et~al.}(1986)\citenamefont {Kardar},
  \citenamefont {Parisi},\ and\ \citenamefont {Zhang}}]{KPZ}%
  \BibitemOpen
  \bibfield  {author} {\bibinfo {author} {\bibfnamefont {M.}~\bibnamefont
  {Kardar}}, \bibinfo {author} {\bibfnamefont {G.}~\bibnamefont {Parisi}},\
  and\ \bibinfo {author} {\bibfnamefont {Y.-C.}\ \bibnamefont {Zhang}},\ }\href
  {https://doi.org/10.1103/PhysRevLett.56.889} {\bibfield  {journal} {\bibinfo
  {journal} {Phys. Rev. Lett.}\ }\textbf {\bibinfo {volume} {56}},\ \bibinfo
  {pages} {889} (\bibinfo {year} {1986})}\BibitemShut {NoStop}%
\end{thebibliography}%

\typeout{get arXiv to do 4 passes: Label(s) may have changed. Rerun}
\end{document}